\documentclass[submission,copyright,creativecommons]{eptcs}
\providecommand{\event}{ACL2 2026} 

\usepackage{iftex}

\ifpdf
  \usepackage{underscore}         
  \usepackage[T1]{fontenc}        
\else
  \usepackage{breakurl}           
\fi

\usepackage{enumitem}
\newtheorem{remark}{Remark}

\title{Formalizing the Chandy–Lamport Distributed Snapshot Reordering Theorem in ACL2}
\author{Mohammad Bin Monjil
\institute{Analog Devices Inc.\\Wilmington, MA 01887. USA}
\email{mohammadbin.monjil@analog.com}
\and
Sandip Ray
\institute{Department of ECE,
University of Florida \\
Gainesville, Fl 32606.  USA}
\email{\quad sandip@ece.ufl.edu}
}
\def\titlerunning{Chandy-Lamport Reordering in ACL2}
\def\authorrunning{Monjil \& Ray}
\begin{document}
\maketitle

\begin{abstract}
The correctness of the Chandy–Lamport snapshot algorithm relies on a reordering argument that relates the recorded snapshot to a reachable global state. The original proof observes that, whenever a postrecording event immediately precedes a prerecording event, the two events can be exchanged without changing the relevant execution state. Repeated application of this transformation yields an equivalent execution in which all prerecording events occur before all postrecording events. We present an ACL2 formalization of this argument. Our model captures process steps, FIFO communication channels, checkpoint and marker behavior, and the partition of events relative to the snapshot cut. We prove the local swap property and use it to establish the global reordering theorem, showing that the reordered computation preserves process-local states and channel contents. 

\end{abstract}

\section{Introduction}

Distributed computations evolve through the actions of multiple processes that execute concurrently and communicate through messages. Reasoning about the global state of such a computation is inherently difficult: there is generally no instant at which a distinguished observer can simultaneously inspect the local state of every process and the contents of every communication channel. Nevertheless, consistent global states are fundamental to many distributed system tasks, including checkpointing, recovery, debugging, detection of stable properties, and reasoning about termination and deadlock. The goal of a \textit{distributed snapshot problem} is to determine how such a global state can be recorded while the underlying computation continues to execute.  The Chandy-Lamport snapshot algorithm is the classical solution to this problem \cite{ChandyLamport85}. The algorithm allows the processes of an asynchronous distributed system to record a consistent global snapshot without suspending normal computation. A process records its local state and propagates distinguished marker messages along its outgoing channels. The markers allow receiving processes to determine which messages should be regarded as having been in transit at the snapshot boundary. Under the usual assumptions, including reliable FIFO communication channels, the recorded process states and channel states together form a consistent snapshot of the distributed computation.

In this paper, we present an ACL2 formalization and proof of the execution reordering theorem underlying the correctness argument for the Chandy-Lamport algorithm. Consider an execution whose events are classified according to whether they occur before or after the process at which they execute records its local state. We refer to these as \textit{prerecording} and \textit{postrecording} events.   The theorem then states that such an execution can be transformed into an equivalent execution in which all prerecording events occur before all postrecording events, while preserving the process-local states and channel contents relevant to the computation. The boundary between these two groups of events therefore exposes the global state represented by the recorded snapshot. 


The proof of the reordering theorem above depends on a seemingly simple local observation: if a postrecording event immediately precedes a prerecording event, then the two events occur in the wrong order relative to the desired global cut;  the classical argument then observes that such a pair can be exchanged.  
Repeated exchanges then move prerecording events toward the beginning of the execution and postrecording events toward the end, eventually producing the desired ordering. Viewed abstractly, the transformation resembles sorting the execution according to the before-cut and after-cut classification. The induction proving the global theorem formalizes this repeated transformation and establishes that each step preserves the execution behavior required by the final result.

The local swap theorem mentioned above is concisely stated in the original paper and the argument discharged in a few sentences.  In a mechanized proof, however, the conditions that make the exchange valid must be represented explicitly and shown to be sufficient. An event can modify not only the local state of the process at which it occurs but also shared representations of communication state. Send events add messages to channels, receive events remove them, and marker events participate in the protocol that determines channel-state recording. Consequently, swapping two events requires precise reasoning about the process states, channel contents, event enabledness, FIFO ordering, and the relationship between ordinary messages and snapshot markers.  Our ACL2 development models these components directly. A distributed computation is represented as a sequence of process steps over a global system state containing the local states of the participating processes and the contents of FIFO communication channels. Snapshot execution augments this model with checkpoint and marker behavior and with the classification of events relative to the recording cut. Within this model, we prove the local swap property required by the global theorem: when an adjacent postrecording event is followed by a prerecording event, executing the two in the opposite order preserves the relevant resulting process states and channel contents. This result provides the commutativity step used inside the induction establishing global reordering.

One upshot of our formalization is that it exposes assumptions that are easy to leave implicit in an informal presentation. For example, the proof depends on the relationship between process order and the recording cut, on the structure of FIFO channels, and on the fact that exchanging events at distinct processes does not disturb the message dependencies represented in the execution.   Marker handling introduces additional structure as marker events are not merely ordinary computation steps: they determine when local states are recorded and which messages are incorporated into channel snapshots. 
The global construction itself is simple: repeatedly exchange an adjacent postrecording/prerecording pair until no such inversion remains, using the number of inversions as a termination measure. The subtlety exposed by mechanization is that prerecording and postrecording are not static labels on events; their classification depends on checkpoint metadata accumulated along the execution prefix. We must therefore show that each exchange preserves the metadata needed to classify the remaining suffix, as well as legality and the relevant execution state. The resulting ACL2 proof makes explicit the invariants that justify this otherwise straightforward sorting argument.  More broadly, the theorem is representative of a common style of reasoning about concurrent systems. Correctness arguments often transform one execution into another by commuting independent transitions until the execution has a form in which the desired property is easier to establish. Similar reasoning occurs in partial-order methods, serializability arguments, refinement proofs, and proofs based on normalization of concurrent executions. Informal proofs often summarize these transformations in a few sentences as the intended independence relation is apparent to a human reader, but mechanization requires a precise account of both the independence conditions and the state preservation properties that justify the transformation. Our work provides a compact but nontrivial case study of mechanizing this style of argument.

The paper makes the following important contributions.
\begin{itemize}[noitemsep,topsep=0pt]
\item We develop an ACL2 model of the execution structure required for the Chandy-Lamport reordering argument, including local steps, FIFO communication channels, checkpoint and marker behavior, and the classification of events as prerecording or postrecording.
\item We formalize and prove the global execution reordering theorem: an execution can be transformed into an equivalent execution in which all prerecording events precede all postrecording events while preserving the local states and channel contents required for snapshot correctness.
\item As the key lemma, we establish a local commutativity theorem showing that an adjacent postrecording/prerecording event pair can be exchanged without changing the relevant execution behavior.
\item We mechanize the inductive argument that lifts this local exchange property to the complete execution transformation, making explicit the invariants and independence conditions that are implicit in the classical proof.
\end{itemize}

The remainder of the paper is organized as follows.  Section \ref{sec:background} discusses the Chandy-Lamport Algorithm and summarizes the informal proof.  Section \ref{sec:model} presents our ACL2 model.  We discuss the proof in Sections \ref{sec:swap} and \ref{sec:global}.  Section \ref{sec:discuss} discusses some of the lessons learned from the proof development process.  We discuss related work in Section \ref{sec:related} and conclude in Section \ref{sec:concl}.

\section{Background: Chandy-Lamport Algorithm and Informal Proof}
\label{sec:background}

\subsection{Distributed Snapshot Algorithm}

Consider a distributed system consisting of a finite collection of processes that communicate by sending messages over directed FIFO channels. Each process maintains a local state; the global state of the system consists of the collection of all local states together with the contents of all communication channels. An execution is generated by local process steps and communication events, including message sends and receives. We assume reliable communication: messages are neither lost nor duplicated, and messages sent along a channel are received in FIFO order.  The Chandy-Lamport algorithm records a consistent global snapshot without suspending the underlying distributed computation. The snapshot contains a recorded local state for every process and a recorded state for every communication channel. Intuitively, a channel state contains the messages that were in transit across the snapshot boundary: messages sent before the sender records its state but received after the receiver records its state.

The Chandy-Lamport algorithm operates as follows.  A snapshot is initiated when some process $p$ records its local state. After recording, $p$ sends a distinguished \emph{marker} message on each of its outgoing channels before sending any subsequent ordinary message on those channels. A process $q$ that receives a marker for the first time records its own local state and subsequently sends markers on all of its outgoing channels. Thus, the recording activity propagates through the system without requiring a global clock or simultaneous action by the processes.  Markers also determine the recorded state of each incoming channel. Suppose process $p$ has recorded its local state but has not yet received a marker on an incoming channel $c$. Ordinary messages received on $c$ during this interval are recorded as part of the snapshot state of $c$. When the marker on $c$ arrives, recording for that channel terminates. If the first marker received by $p$ arrives on $c$, then $p$ records the state of $c$ as empty, since FIFO ordering guarantees that every ordinary message sent on $c$ before the marker has already been received.

\begin{remark}
The FIFO assumption is central to the recording mechanism. A marker separates messages sent before the sender's recording event from messages sent afterward. Since the marker cannot overtake earlier messages on the same channel, its arrival provides the receiver with enough information to determine the portion of the channel state that crosses the recording boundary.
\end{remark}

\noindent Although the protocol is distributed, it induces a natural partition of the events of an execution. For each process $p$, let $r_p$ denote the event at which $p$ records its local state. An event executed by $p$ before $r_p$ is a \emph{prerecording} event, and an event executed after $r_p$ is a \emph{postrecording} event. The collection of the local recording points therefore defines a cut through the distributed execution. These recording events generally occur at different positions in the original execution; the algorithm does not require them to occur simultaneously.

\subsection{Execution Reordering}

The central theorem formalized in this paper is that the execution can be reordered so that the distributed recording cut becomes a single global boundary.
Let $\sigma = e_1,e_2,\ldots,e_n$ be an execution containing the events relevant to a completed snapshot. Each event $e_i$ is classified as either prerecording or postrecording according to the recording event of the process on which it occurs. In the original execution, prerecording and postrecording events may be interleaved. Thus, there may exist indices $i$ for which $e_i$ is postrecording while $e_{i+1}$ is prerecording.
The key local observation in the Chandy-Lamport argument is that the pair can be exchanged, replacing the fragment $\ldots,e_i,e_{i+1},\ldots$ with $\ldots,e_{i+1},e_i,\ldots$. The two events cannot belong to the same process. If they did, a postrecording event of that process would precede a prerecording event of the same process, contradicting the local event order around the recording point. The events therefore belong to distinct processes. Subject to the communication dependencies of the execution, their order can be exchanged without changing the local states and channel contents produced by the computation.
Repeated application of this exchange eliminates inversions between postrecording and prerecording events. Equivalently, one may regard the transformation as sorting the execution according to the prerecording/postrecording classification. Once no such inversion remains, the reordered execution $\sigma' = e'_1,\ldots,e'_n$ has some index $k$ such that every event in the prefix $e'_1,\ldots,e'k$ is prerecording and every event in the suffix $e'{k+1},\ldots,e'_n$ is postrecording.  The reordering theorem can therefore be stated informally as follows.

\medskip\noindent \textbf{Execution-Reordering Theorem.}
\textit{Let $\sigma$ be an execution containing the recording events of a completed Chandy-Lamport snapshot. Then there exists an equivalent execution $\sigma'$ obtained by reordering events of $\sigma$ such that: (1) every prerecording event in $\sigma'$ precedes every postrecording event; (2) the relative ordering required by each process and each FIFO communication channel is preserved; and (3) the reordered computation preserves the local states and channel contents relevant to the original execution.}

\medskip

\noindent The proof is by induction over the execution transformation. If the execution contains no postrecording event before a prerecording event, the desired ordering has been obtained. Otherwise, an adjacent inverted pair is identified and exchanged using the local commutativity property. The resulting execution has one fewer inversion while preserving the required behavior. Repeating the argument yields an execution in which all prerecording events form a prefix.  Note that this global result is stronger than the statement that a single adjacent pair can be exchanged. The local exchange establishes the primitive transformation; the reordering theorem establishes that the transformation can be applied repeatedly across an arbitrary execution while maintaining the properties needed at every intermediate step.

\subsection{Role of Reordering in Snapshot Correctness}

The significance of the reordering theorem is that it converts a collection of process-local recording points into a global state boundary.  Note that in the original execution, the processes record their local states at different times. Consequently, there need not be a single point in the original event sequence at which all recorded local states occur simultaneously. This is precisely what makes correctness of a distributed snapshot nontrivial: the snapshot is assembled from observations made at different positions in an asynchronous computation, yet it must nevertheless represent a meaningful global state.

Consider the reordered execution $\sigma'$ supplied by the theorem. Since every prerecording event occurs before every postrecording event, there is now a single position in the execution separating these two classes. Let $S$ denote the global state reached after execution of the prerecording prefix $e'_1,\ldots,e'_k$ and before execution of the postrecording suffix $e'_{k+1},\ldots,e'_n$. This boundary is the global cut induced by the reordered execution.  For each process $p$, its local component of $S$ is the state recorded when $p$ takes its snapshot. All events of $p$ preceding its recording point occur in the prefix, while all subsequent events occur in the suffix. Consequently, the collection of process states at the cut agrees with the collection of local states recorded by the algorithm.
The communication channels require an additional argument. A message belongs to the recorded state of a channel precisely when it crosses the recording cut: its send occurs before the sender's recording point while its receive occurs after the receiver's recording point. In the reordered execution, such a message has been sent before the global cut but has not yet been received at the cut. It therefore appears in the channel contents of $S$. Conversely, messages whose sends and receives both occur before the cut have already been consumed, while messages sent only after the cut are not yet present. The marker protocol, together with FIFO ordering, ensures that the algorithm records exactly the messages satisfying this crossing condition.


The theorem provides the central structural connection between the operational behavior of the distributed snapshot protocol and the ``global state interpretation'' of its result.  The snapshot algorithm does not make the individual process recording events simultaneous in the actual execution. Rather, the reordering theorem establishes an equivalent execution in which those local recording points can be viewed as a single global cut. Correctness then follows by showing that the process and channel states recorded by the protocol coincide with the global state at this cut.

\section{ACL2 Model of Chandy-Lamport Algorithm}
\label{sec:model}

We model the distributed computation as an executable transition system in ACL2. The model separates the application-specific behavior of processes from communication and checkpointing, so that the snapshot protocol is defined independently of the particular distributed computation being executed.

\subsection{State and Distributed Computation}

The global state contains the process identifiers, the states of the individual processes, and the communication channels. We use the \texttt{records} book of Kaufmann and Sumners~\cite{KaufmannSumners02} to represent both structured states and vectors indexed by process identifiers. Some representative accessors are shown below.
\begin{verbatim}
(defmacro procs (s) `(g :procs ,s)) 
(defmacro channels (s)  `(g :channels ,s))
(defmacro local-state (p) `(g :local-state ,p)) 
(defmacro nbrs-to (p) `(g  :nbrs-to ,p))
(defmacro nbrs-from (p) `(g :nbrs-from ,p))
(defmacro channel-state (i j chans) `(g ,i (g ,j ,chans)))
\end{verbatim}
Thus, \texttt{(g i (procs st))} denotes the record for process \texttt{i}, and \texttt{channel-state} accesses the FIFO channel from one process to another. Channels are lists: sending appends a message and receiving removes the head message. The record representation is useful beyond notational convenience. In particular, it avoids carrying separate well-formedness hypotheses for nested state structures, and its read/write rewrite rules support the commutativity reasoning used in Section \ref{sec:swap}.

The application executed by the processes is deliberately abstract. We use \texttt{encapsulate} to introduce the application-level operations.
\begin{verbatim}
(encapsulate
 (((update-local-state-rcv * * *) => *)
  ((update-local-state-normal *) => *)
  ((message-to-send? * *) => *)
  ((create-compute-message * *) => *))
  ...
  (defthm msg-type-of-create-compute-message
   (equal (msg-type (create-compute-message local-state nbr)) :normal))
   ...)
\end{verbatim}
Here \texttt{update-local-state-normal} is an internal computation step; \texttt{update-local-state-rcv} describes the effect of receiving an application message; the predicate \texttt{message-to-send?} determines whether an ordinary message is sent to an outgoing neighbor; and \texttt{create-compute-message} constructs that message. The theorem shown above is the only constraint needed here on the constructed message. The checkpointing model is parameterized over both the distributed application and its communication topology: the network topology and initial process states are abstracted similarly through constrained functions for incoming and outgoing neighbors and for initial local state. 

\subsection{Representing a Snapshot}

Each process maintains a set of snapshot identifiers and a record mapping each identifier to a snapshot entry. A snapshot entry stores the saved local state, the recorded states of incoming channels, the incoming neighbors from which markers are still expected, and the status of the snapshot. A fresh entry is constructed as follows. 
\begin{verbatim}
(defun make-snapshot-entry (local-snap-shot waiting-marker-from j)
  (let ((cs (if j (s j nil nil)   ;; explicit empty snapshot for channel j
               nil)))
    (>_ :status :checkpointing
        :local-snap-shot local-snap-shot
        :channel-snapshots cs
        :waiting-marker-from waiting-marker-from)))
\end{verbatim}
Here \texttt{>\_} represents update to an empty record.  The argument \texttt{j} identifies the channel on which the first marker was received; that channel is initialized with an empty snapshot. For an initiating process, \texttt{j} is \texttt{nil}. Snapshot identifiers are generated locally as the pair consisting of an initiating process identifier and its checkpoint counter, permitting multiple snapshots without a global snapshot counter.

Checkpoint initiation is captured by \texttt{step-checkpoint}:

\begin{verbatim}
(defun step-checkpoint (st i)
  (let* ((procs       (procs st))
         (channels    (channels st))
         (p           (g i procs))
         (sid         (list i (counter p)))
         (local-state (local-state p))
         (nbrs-to     (nbrs-to p))
         (procs       (start-checkpoint-helper procs i))
         (msg         (create-marker-message local-state sid))
         (channels    (send-msg-all-outgoing-channels msg i nbrs-to channels))
         (st          (>st :procs procs
                           :channels channels)))
    st)) 
\end{verbatim}
The helper \texttt{start-checkpoint-helper} saves the current local state in a new snapshot entry, initializes the set of expected incoming markers, installs the entry under \texttt{sid}, and increments the process's checkpoint counter. The function \texttt{create-marker-message} constructs a marker carrying \texttt{sid}, and \texttt{send-msg-all-outgoing-channels} appends that marker to every outgoing FIFO channel.

Marker receipt distinguishes the first marker for a snapshot from later markers. On the first marker, the receiving process saves its local state, begins waiting for markers on the remaining incoming channels, and propagates the marker to its outgoing neighbors. Each later marker closes the corresponding incoming channel; when no markers remain outstanding, the local snapshot is marked \texttt{:done}.  Ordinary messages received while a snapshot is open implement the Chandy--Lamport channel-recording rule. The function \texttt{record-msg-in-snapshots} examines each active snapshot and records an arriving message from neighbor \texttt{j} exactly when that snapshot is still checkpointing and its marker from \texttt{j} has not yet arrived.

\subsection{Executions and Legality}

An input identifies the process taking a step, the transition type, and, for a receive, the sending process. The top-level function \texttt{system-step} dispatches an input to the appropriate transition. The model includes ordinary computation, receive, checkpoint initiation, crash, recovery, and no-operation transitions. Crash and recovery belong to the broader checkpointing model but are not part of the Chandy--Lamport reordering argument considered here.

An execution is a list of inputs. The function \texttt{run-imp} recursively applies \texttt{system-step} to such a list, while \texttt{run-imp-trace} additionally retains the intermediate states. Since the later reordering proof depends critically on whether transitions remain enabled when exchanged, we explicitly distinguish syntactic input sequences from legal executions. For example, a receive is legal only when its sender and receiver are valid processes, the sender is an incoming neighbor of the receiver, and the corresponding channel is nonempty. Protocol restrictions similarly constrain checkpoint, crash, and recovery transitions.  Legality of an entire execution is defined recursively:
\begin{verbatim}
(defun legal-input-sequencep (st inputs)
  (if (endp inputs) t
    (and (legal-inputp st (first inputs))
         (legal-input-sequencep (system-step st (first inputs)) (rest inputs)))))
\end{verbatim}

\section{A Local Swap Theorem}
\label{sec:swap}


\subsection{Swappability and State Equivalence}

We call two inputs \textit{swappable} when they execute at different processes and both execution orders are legal.  Note that requiring legality in both orders is important since enabledness is state dependent. For example, a receive is legal only if its incoming channel is nonempty; an event moved ahead of another event must therefore already be enabled before that event executes.



\begin{verbatim}
(defun two-imp-inputs-swappable-p (st input-1 input-2)
  (and (not (equal (pid input-1) (pid input-2)))
       (legal-inputp st input-1)
       (legal-inputp (system-step st input-1) input-2)
       (legal-inputp st input-2)
       (legal-inputp (system-step st input-2) input-1)))
\end{verbatim}

 The two execution orders need not produce states that are literally equal. For the reordering proof we instead use \texttt{state-equivalent-p}
 \begin{verbatim}
(defun state-equivalent-p (st-1 st-2)
  (and (equal (proc-ids st-1) (proc-ids st-2))
       (equal (channels st-1) (channels st-2))
       (procs-equivalent-p (proc-ids st-1) (procs st-1) (procs st-2))
       (cl-checkpoint-control-equivalent-p (proc-ids st-1) 
                                           (procs st-1) 
                                           (procs st-2))))
\end{verbatim}
Here, \texttt{proc-ids} is the list of processes contained in the state record, which must be equal for two equivalent states and remains unchanged throughout execution. \texttt{procs-equivalent-p} compares the application-visible local state and topology of corresponding processes. In addition, the predicate \newline\texttt{cl-checkpoint-control-equivalent-p} compares checkpoint-control information, including process counters and snapshot-identifier lists. This additional state is needed so that equivalence can subsequently be propagated through checkpoint operations in a common postfix. We discuss this choice further in Section \ref{sec:discuss}.

The generic commutativity result is then expressed as follows.
\begin{verbatim}
(defthm two-imp-inputs-commute
  (implies (two-imp-inputs-swappable-p st input-1 input-2)
   (state-equivalent-p (run-imp st (list input-1 input-2))
                       (run-imp st (list input-2 input-1)))))
\end{verbatim}


\subsection{Relating Swappability to the Snapshot Cut}

The generic theorem above does not itself determine whether the two inputs lie before or after the snapshot cut. We track this information with an auxiliary cut-metadata record \texttt{m}. For the target snapshot, the metadata records which processes have not yet taken their local cuts, which incoming markers remain outstanding, and the input sequences classified as before-cut and after-cut.  The function \texttt{process-cut-step} advances this metadata by one input in parallel with \texttt{system-step}. Before processing the checkpoint-specific effect of an input, it classifies that input according to whether its process has already taken its cut. The invariant \texttt{cut-meta-imp-consistent-p} relates this auxiliary representation to the checkpoint information stored in the implementation state.

An adjacent postrecording/prerecording pair is identified by the following predicate.
\begin{verbatim}
(defun post-pre-swap-start-p (st m input-1 input-2)
  (let* ((m-after-1 (process-cut-step input-1 st m)))
    (and (cut-markers-in-transit-p m st)
         (cut-meta-imp-consistent-p m st)
         (good-cut-meta-p m)
         (good-state-p st)
         (legal-input-sequencep st (list input-1 input-2))
         (not (cm-cut-not-taken-p m (pid input-1)))
         (cm-cut-not-taken-p m-after-1 (pid input-2)))))
\end{verbatim}
The final two conjuncts express the essential cut condition: the process executing \texttt{input-1} has already taken its cut, whereas the process executing \texttt{input-2} has not. They also imply that the two inputs belong to different processes.

The main obligation is to show that the pair remains legal after the exchange. Most cases follow from the fact that the inputs operate at distinct processes and from preservation properties of the state components they access. The interesting case is when the prerecording input is a receive from the process executing the postrecording input.
Legality of the original order alone is not enough in this case: the postrecording input might, in principle, have placed the very message on the channel that enables the subsequent receive. The invariant \texttt{cut-markers-in-transit-p} rules this out. Since the sender has already taken its cut while the receiver has not, the sender's checkpoint marker must already occur somewhere in the FIFO channel to that receiver. Hence the channel was nonempty even before the postrecording input executed, and moving the receive earlier remains legal. The marker need not be at the head of the channel; its presence anywhere in the FIFO is sufficient.  These arguments establish the bridge from cut position to generic swappability:
\begin{verbatim}
(defthm post-pre-two-imp-inputs-swappable-p
  (implies (post-pre-swap-start-p st m input-1 input-2)
           (two-imp-inputs-swappable-p st input-1 input-2)))
\end{verbatim}
Instantiating the generic commutativity theorem therefore gives the local post/pre swap theorem:
\begin{verbatim}
(defthm post-pre-two-imp-inputs-commute-under-state-equivalence
  (implies (post-pre-swap-start-p st m input-1 input-2)
   (state-equivalent-p (run-imp st (list input-1 input-2))
                       (run-imp st (list input-2 input-1)))))
\end{verbatim}

\subsection{Swapping Within an Execution}

The theorem above places the two inputs at the beginning of an execution. In the global proof, however, an inverted pair may occur after an arbitrary prefix and before an arbitrary postfix. Let \texttt{swap-st} be the state reached after executing the prefix and \texttt{m-at-swap} the corresponding cut metadata. Applying the local theorem at that point yields equivalent states after the two possible orders. Since \texttt{state-equivalent-p} is preserved by a common legal postfix, the exchange can be lifted to the surrounding execution:


\begin{verbatim}
(defthm one-post-pre-swap-with-prefix-and-postfix-final
  (let* ((swap-st (run-imp st prefix))
         (original-inputs (append (append prefix  (list input-post input-pre))
                                   postfix))
         (swapped-inputs (append (append prefix (list input-pre input-post)) 
                                 postfix)))
    (implies (and (legal-input-sequencep st original-inputs)
                  (post-pre-swap-start-p swap-st m-at-swap input-post input-pre))
             (state-equivalent-p (run-imp st original-inputs) 
                                 (run-imp st swapped-inputs)))))
\end{verbatim}

     
\section{Proving Global Reordering}
\label{sec:global}

\subsection{Repeated Swapping}

The function \texttt{swap-first-after-before} scans an input sequence, advancing the implementation state and cut metadata over the unchanged prefix, and exchanges the first adjacent pair satisfying  the predicate \texttt{post-pre-swap-start-p}. If no such pair is encountered, the input sequence is unchanged. The function \texttt{reorder-inputs} repeatedly performs this transformation.
\begin{verbatim}
(defun reorder-inputs (st m inputs)
  (declare (xargs :measure (inversion-count st m inputs)))
  (let ((current-count (inversion-count st m inputs)))
     (if (zp current-count) inputs
       (let* ((next-inputs (swap-first-after-before st m inputs))
              (next-count (inversion-count st m next-inputs)))
          (if (< next-count current-count)
              (reorder-inputs st m next-inputs)
            inputs)))))
\end{verbatim}
The measure \texttt{inversion-count} counts, for every postrecording input, the number of prerecording inputs occurring later in the sequence. Classification is performed using the evolving cut metadata, so an inversion count of zero means that no postrecording input precedes a prerecording input.  The main termination obligation is to prove that whenever an inversion exists, \texttt{swap-first-after-before} strictly decreases this count. At the level of an ordinary list permutation this is immediate: exchanging an adjacent post/pre pair removes exactly one inversion. The ACL2 argument is more subtle as the before/after classification of the remaining suffix depends on the metadata obtained by processing the prefix. We therefore prove that processing a swappable post/pre pair in either order produces the same cut metadata. Consequently, exchanging the pair does not alter the classification of the common suffix, and its contribution to the inversion count is unchanged. This yields the following theorem.
\begin{verbatim}
(defthm positive-inversion-count-implies-swap-decreases
  (implies (and (not (zp (inversion-count st m inputs)))
                (cut-markers-in-transit-p m st)
                (cut-meta-imp-consistent-p m st)
                (good-cut-meta-p m)
                (good-state-p st)
                (legal-input-sequencep st inputs))
          (< (inversion-count st m (swap-first-after-before st m inputs))
             (inversion-count st m inputs))))
\end{verbatim}
This theorem both supplies the measure proof for \texttt{reorder-inputs} and establishes that repeated swapping eventually reaches a zero-inversion sequence.

The second obligation is semantic: repeated swapping must preserve the relevant execution state. One application of \texttt{swap-first-after-before} preserves \texttt{state-equivalent-p} by the prefix/postfix swap theorem of Section~4. The proof follows the recursive scan of the function: when the target pair is encountered, the local swap theorem applies; otherwise, the leading input is retained and the induction hypothesis is applied to the suffix from the state and metadata produced by that input.

The complete result follows by induction on the inversion count. Each recursive call first produces a state-equivalent execution through one swap and then invokes the induction hypothesis on a sequence with fewer inversions. Transitivity of \texttt{state-equivalent-p} combines these steps:
\begin{verbatim}
(defthm reorder-inputs-preserves-run
  (implies (and (true-listp inputs)
                (cut-markers-in-transit-p m st)
                (cut-meta-imp-consistent-p m st)
                (good-cut-meta-p m)
                (good-state-p st)
                (legal-input-sequencep st inputs))
   (state-equivalent-p (run-imp st inputs)
                       (run-imp st (reorder-inputs st m inputs)))))
\end{verbatim}

\subsection{Obtaining the Before/After Partition}

Termination at zero inversions establishes that no postrecording input precedes a prerecording input, but the global theorem requires a more explicit characterization of the resulting sequence. We define \texttt{before-cut-inputs} and \texttt{after-cut-inputs} to extract the two subsequences while advancing the same implementation state and cut metadata used for classification. Both functions preserve the relative order of inputs within the corresponding subsequence.

We prove first that a zero-inversion sequence is already equal to its before-cut subsequence followed by its after-cut subsequence. The proof is by induction on the input sequence. If the first input is prerecording, it contributes no inversion and is placed at the front of the before-cut projection. If it is postrecording, zero inversions implies that the remainder contains no prerecording input, and hence the complete sequence belongs to the after-cut portion.  For the recursive case of \texttt{reorder-inputs}, we additionally show that one application of \texttt{swap-first-after-before} leaves both projections unchanged. This follows because the transformation exchanges only one adjacent post/pre pair: it changes their relative position across the two classes but does not change the relative order within either class. Combining these facts with induction on the decreasing inversion count gives the following theorem.
\begin{verbatim}
(defthm reorder-inputs-returns-before-append-after
(implies (and (true-listp inputs)
              (cut-markers-in-transit-p m st)
              (cut-meta-imp-consistent-p m st)
              (good-cut-meta-p m)
              (good-state-p st)
              (legal-input-sequencep st inputs))
        (equal  (reorder-inputs st m inputs)
                (append (before-cut-inputs st m inputs)
                        (after-cut-inputs st m inputs)))))
\end{verbatim}

\subsection{The Global Reordering Theorem}

The results above apply to a general input sequence satisfying the cut invariants. We finally instantiate them on a complete Chandy-Lamport checkpoint segment. Such a segment begins with a legal \texttt{:start-checkpoint} input and ends at the first point at which every process has taken its local cut and all markers required for the target snapshot have been received. This condition is captured by the following.
\begin{verbatim}
(defun checkpoint-start-end-segment-p (st input-seg)
  (and (consp input-seg)
       (equal (ttype (first input-seg)) :start-checkpoint)
       (good-state-p st)
       (legal-input-sequencep st input-seg)
       (checkpoint-completes-at-segment-end-p 
         input-seg st
         (checkpoint-segment-initial-meta st input-seg))))
\end{verbatim}
Here \texttt{checkpoint-segment-initial-meta} constructs fresh cut metadata for the snapshot initiated by the first input. Initially every process is prerecording and the accumulated before- and after-cut sequences are empty. The predicate \texttt{checkpoint-completes-at-segment-end-p} requires the target checkpoint to be incomplete on every proper prefix and complete after the entire segment; thus the segment ends exactly when collection of the snapshot completes.

Scanning such a segment yields the two sequences \texttt{checkpoint-segment-before-cut-inputs} and \texttt{checkpoint-segment-after-cut-inputs}. The partition theorem of the previous subsection shows that their concatenation is precisely the result returned by \texttt{reorder-inputs}. Combining this fact with \texttt{reorder-inputs-preserves-run} yields the main theorem:
\begin{verbatim}
(defthm checkpoint-complete-segment-reordered-run-state-equivalent
 (implies (checkpoint-start-end-segment-p st input-seg)
          (state-equivalent-p 
           (run-imp st input-seg)
           (run-imp
             st
             (append
               (checkpoint-segment-before-cut-inputs st input-seg)
               (checkpoint-segment-after-cut-inputs st input-seg))))))
\end{verbatim}
The second execution contains exactly the prerecording inputs of the original checkpoint segment followed by exactly its postrecording inputs. The theorem thus establishes the Chandy-Lamport condition that this globally reordered execution is state-equivalent to the original execution.

\begin{remark}
The theorem above states the result for the checkpoint segment itself. The segment need not begin at the start of a system execution: its initial state may be the state reached after an arbitrary execution prefix. We can additionally lift the result through a common surrounding execution. If a checkpoint segment occurs after a prefix and is followed by a legal postfix over the transition classes for which \texttt{state-equivalent-p} is preserved, replacing that segment by its prerecording inputs followed by its postrecording inputs yields a state-equivalent final execution. Thus, the reordering can be applied to a completed checkpoint occurring within a larger run, rather than only to an execution consisting solely of that checkpoint segment.    
\end{remark}

\section{Discussion and Lessons from Mechanization}
\label{sec:discuss}

\subsection{What A Hand Proof Hides}

The Chandy-Lamport reordering argument is strikingly short on paper. Once a postrecording event is immediately followed by a prerecording event, the two events belong to different processes, and the informal proof treats their exchange as essentially immediate. Mechanization shows that this intuition hides an important distinction: events belonging to different processes need not be independent, because they can still interact through communication channels.  A representative case occurs when the prerecording input is a receive from the process executing the preceding postrecording input. In the original order, the receive is legal because its incoming channel is nonempty after the postrecording input executes. Simply knowing that the two inputs belong to different processes does not imply that the receive was already legal before that input. For example, the first input could conceivably have sent the message that enabled the receive. If so, exchanging the two inputs would not produce a legal execution.

The snapshot protocol itself supplies the missing argument. Since the sender is already postrecording while the receiver is still prerecording, the sender has already taken its cut and sent a marker toward the receiver, whereas the receiver has not yet received that marker. The marker must therefore already be somewhere in the corresponding FIFO channel. Consequently, the channel was nonempty before the postrecording input executed, and moving the receive earlier is legal. Notice that the marker need not be at the head of the channel; its presence anywhere in the FIFO suffices. This property is captured in our development by the invariant \texttt{cut-markers-in-transit-p}.  This example illustrates the main value of mechanizing the argument. The informal proof is not wrong: the two events are indeed swappable. But a machine-checked proof must identify the precise reason why the communication dependency that appears possible cannot actually arise in a legal Chandy-Lamport execution. The local swap theorem therefore required more than a generic statement that events at different processes commute; it required invariants connecting process cut status, marker propagation, channel contents, and transition legality.

Similar issues arise when the local exchange is lifted to the full reordering theorem. Repeated adjacent swapping resembles a simple sorting procedure, and termination appears to follow immediately from an inversion count. In the mechanized proof, however, whether an input is prerecording or postrecording is not a fixed syntactic tag: its classification depends on the cut metadata accumulated along the preceding execution. Swapping a pair changes the prefix through which the common suffix is reached. Before showing that the inversion count decreases, we therefore had to establish that processing the exchanged pair in either order produces the same relevant metadata, so that the suffix retains the same classification. \textbf{\textit{The arithmetic of the inversion count is simple; proving that the arithmetic is being applied to the same classification is the nontrivial part.}}

The theorem proved here is restricted to ordinary computation, message receipt, and checkpoint initiation from a recovery-free state. This matches the scope of the classical Chandy--Lamport reordering argument rather than reflecting a limitation of the operational model: the model itself includes crash and recovery transitions for the broader checkpointing verification discussed in Section~8. The restriction also does not require checkpoint activity to be serialized; multiple concurrent snapshots with distinct snapshot identifiers remain permitted.

\subsection{Choosing the Right Invariants and Equivalence}

Mechanization also changed the state relation required by the proof. Our initial objective was to show that the two execution orders produced equal application-local states and equal communication channels, matching the quantities compared in the classical argument. This proved too weak when the local swap theorem was lifted through an arbitrary common postfix a later checkpoint initiation could generate different snapshot identifiers if checkpoint counters differed, and a marker could be interpreted as a first or subsequent marker if the two states disagreed on the snapshot identifiers already known to a process.
We therefore strengthened \texttt{state-equivalent-p} to include the checkpoint control information needed by later transitions, while deliberately stopping short of requiring equality of every stored snapshot entry.  The final relation is consequently stronger than the classical statement but no stronger than needed for compositional propagation through the postfix.

A second design choice was to maintain the prerecording/postrecording classification in an auxiliary cut-metadata structure rather than derive it repeatedly from the implementation state. This made the global reordering construction convenient: the same scan could track which processes had taken their cuts, which markers remained outstanding, and the before- and after-cut input sequences. The cost was an additional consistency invariant relating the metadata to the checkpoint information stored in the implementation. The two representations are updated differently at checkpoint initiation, first-marker receipt, later-marker receipt, and transitions concerning other snapshot identifiers, and maintaining their correspondence accounts for a substantial fraction of the supporting proof.

In retrospect, an alternative design could classify or tag the inputs in a preliminary pass and then perform the list-level reordering on the tagged sequence. Such a formulation may reduce some of the metadata reasoning. The present development instead follows the operational execution closely, which makes the connection with the protocol explicit but also exposes the bookkeeping that an informal proof can suppress. The complete development contains more than one thousand ACL2 theorems and supporting lemmas despite the simplicity of the high-level reordering argument. This gap between the size of the paper proof and the mechanized development is itself instructive: most of the formal effort lies not in the final induction, but in identifying and preserving the conditions that make each apparently obvious local transformation legitimate.

\subsection{Practical Implications of the FIFO Requirement}
\label{subsec:fifo}

The invariants discussed above are not merely proof artifacts: they also clarify what an implementation must provide before the Chandy-Lamport argument can be applied at a particular abstraction level. In particular, it is not sufficient that the individual communication mechanisms used by a system are each FIFO; the checkpoint marker and the application messages that it separates must be ordered with respect to one another as part of the same logical FIFO channel.

Consider an implementation in which process $P$ sends checkpoint markers over a control path but ordinary application messages over a separate datapath. Suppose $P$ records its state, sends marker $M$, and then sends an application message $x$. If the two paths do not preserve their relative ordering, $x$ may reach process $Q$ before $M$. Process $Q$ can then receive and process $x$ while it is still prerecording, and subsequently record its local state when $M$ arrives. The resulting cut contains the effect of receiving $x$ at $Q$, while the recorded state of $P$ precedes the send of $x$. This is the familiar inconsistent-cut situation in which an effect is recorded without its cause.

This execution is also precisely the case exposed by the local swap proof. The postrecording send of $x$ at $P$ is followed by a prerecording receive of $x$ at $Q$, but the two events cannot be exchanged: before the send occurs, the receive is not enabled. In our model, \texttt{cut-markers-in-transit-p} rules out this execution because the marker sent by $P$ must already reside in the same FIFO channel from which $Q$ receives. Thus, the mechanized proof makes explicit an implementation-level requirement hidden by the informal phrase ``FIFO channel'': marker and application traffic must share the ordering relation assumed by the proof, or the implementation must provide some other mechanism for accounting for messages that can overtake the marker.

Note that this issue arises naturally in modern distributed communication. For example, MPI's non-overtaking guarantee applies to ordered sends satisfying its matching conditions, while sends issued concurrently by different threads need not have a defined relative order~\cite{MPIStandard}. A checkpoint implementation that sends markers from one thread and application traffic from another therefore cannot infer the required marker/data ordering merely from MPI's point-to-point FIFO semantics. Conversely, systems can enforce or compensate for the requirement explicitly. Apache Flink's aligned checkpointing inserts checkpoint barriers into the data streams so that barriers do not overtake preceding records; its unaligned checkpointing permits barriers to overtake buffered records, but incorporates those in-flight records into the checkpoint state~\cite{FlinkCheckpointing}. These examples illustrate how the assumptions made explicit by the ACL2 proof can guide the correspondence between an abstract snapshot algorithm and its concrete implementation.

\subsection{AI-Assisted ACL2 Proof Development}

ACL2 has long been recognized as having a substantial learning curve. An earlier version of the official ACL2 tutorial estimated that even a user with an appropriate computer science or mathematics background, some familiarity with formal methods and Lisp, and the opportunity to begin with small examples would require ``several months to become an effective ACL2 user'' \cite{ACL2LearningCurveOld}. More recent ACL2 documentation gives a shorter estimate of several weeks for a suitably prepared student, but continues to emphasize the importance of gaining proficiency through progressively more substantial projects \cite{ACL2LearningCurve}. In either case, there is an important distinction between learning the ACL2 language and becoming effective at developing proofs of nontrivial theorems.  When such a proof fails, progress often depends on understanding whether the conjecture is false, an invariant is too weak, a necessary hypothesis is missing, or the proof has been decomposed at the wrong level.
Against this background, the development reported here is noteworthy. The bulk of the mechanization was done by the first author, a beginning ACL2 user working on the project part-time while holding a separate full-time position, with only occasional guidance from the second author, an experienced ACL2 user. We believe that generative AI was an important factor in making this practical. Rather than remaining stuck on a failed proof attempt, the first author could use ChatGPT \cite{OpenAIChatGPT} interactively to explore why a conjecture might fail, generate candidate counterexamples, refine invariants and hypotheses, and propose intermediate lemmas. In effect, AI provided rapid exploratory feedback during precisely the phase of proof development in which a beginning user would otherwise  spend substantial time diagnosing a failed proof.

An early discussion concerning multiple snapshot initiators provides an interesting example. We were considering how the model should treat multiple independently-initiated snapshot marker waves. An initial hypothesis suggested by ChatGPT was that indistinguishable markers (from different initiators) could produce an inconsistent cut by causing a receiver to terminate channel recording too early. ChatGPT proposed a concrete execution in which an application message preceded a marker on the same channel but was supposedly missed by the snapshot. On inspection, this counterexample was invalid: FIFO ordering forces the earlier application message to arrive before the marker. If the receiver has already recorded its local state, the message is  included in the channel snapshot before the marker closes that channel.  When this was pointed out, it produced a second counterexample that was also wrong. It attempted to make a process contribute different local states to two merging marker waves, overlooking the rule that the process records its local state only on its first marker for the undifferentiated snapshot.

The fact that both counterexamples were incorrect did not make the interaction useless. On the contrary, rejecting them sharpened the reasoning. The first failure focused attention on exactly what FIFO ordering guarantees, while the second exposed the importance of one-time local-state recording. The question evolved from trying to construct an inconsistent execution to understanding why the attempted executions were impossible. The resulting conclusion refined the model: multiple initiators may contribute to a single logical snapshot whose marker waves merge, while independently identifiable concurrent snapshots require snapshot identifiers and per-snapshot state.
This pattern recurred during proof development. ChatGPT was used to attack proposed invariants with short candidate executions, suggest missing hypotheses, formulate possible intermediate lemmas, and explore alternative explanations for failed proof attempts. A valid counterexample could eliminate an incorrect invariant quickly; an invalid counterexample could still be informative when determining exactly which semantic property it violated. 

We do not claim from a single development that AI removes ACL2's learning curve. Our experience does suggest, however, that it can substantially reduce one practical barrier faced by new users: the long periods between encountering a failed proof and understanding what to try next. In this project, a beginning user working part-time was able to undertake a nontrivial development with only occasional access to an experienced ACL2 user because many of these exploratory iterations could instead be performed interactively with AI. Expert guidance remained important for the overall modeling strategy, selection of abstractions, and organization of the proof, but continuous expert supervision was not required.

It is equally important to distinguish AI-assisted \emph{proof development} from proof \emph{checking}. ChatGPT's responses were not trusted, as the two incorrect counterexamples above illustrate. AI-generated invariants, lemmas, counterexamples, proof decompositions, or ACL2 hints have no formal status simply because the AI proposes them. Every theorem reported in this development was ultimately proved and checked by ACL2. Thus, errors or hallucinations by the AI can waste time or lead exploration in the wrong direction, but they do not weaken the correctness guarantee of the completed mechanization.  This separation is particularly attractive in interactive theorem proving. Generative AI changes the economics of \emph{finding} the proof without changing the trusted basis of the proof: candidate arguments, counterexamples, and lemmas become inexpensive to explore, while ACL2 remains the final arbiter of correctness. Our experience suggests a useful division of labor in which AI provides rapid exploratory feedback, an experienced user provides occasional higher-level strategic guidance, and the theorem prover independently checks the resulting formal argument.

\section{Related Work}
\label{sec:related}

Mechanized reasoning about concurrent and distributed systems in the Boyer-Moore theorem provers has a long history.  Notable works with NQTHM and PC-NQTHM include, among others, temporal reasoning about concurrent programs, verification of an incremental garbage collector,  verification of Byzantine agreement and clock-synchronization algorithms, and formalization of Unity proof rules \cite{Russinoff92,Russinoff94,Goldschlag92,BevierYoung92}.  In ACL2, Moore showed how to formalize a ``uniprocessor view'' to reason about  arbitrary interleavings of a concurrent program through an executable operational model~\cite{Moore99}. Moore and Porter verified mutual exclusion for a Java program with an unbounded number of threads executing in a JVM model~\cite{MoorePorter02}. Ray and Sumners developed a general framework for verification of reactive concurrent programs through stuttering refinement~\cite{RaySumners13}. Sumners has pursued this line extensively, including proof reductions for refinement of asynchronous systems and reasoning about fairness, progress, and deadlock~\cite{Sumners17}.

An earlier connection  particularly relevant to this paper is a hand proof by Blumofe, Plaxton, and Ray of correctness for the nonblocking concurrent deque \cite{BlumofePlaxtonRay99}. The proof characterizes correctness by transforming fine-grained concurrent behaviors through sequences of event transpositions. As in the argument considered here, reordering an execution is itself the vehicle for establishing correctness. Sumners subsequently mechanized the  verification in ACL2 \cite{Sumners00}. He observed that the hand proof required substantial case analysis over reachable program states and found a direct refinement proof prohibitively complex. He replaced the direct transformation argument with an incremental stuttering refinement proof through an intermediate model. 
Our work revisits the execution transformation reasoning in a different setting. In our work, the transformation is driven by the prerecording/postrecording partition: the principal local result establishes when an adjacent postrecording event and prerecording event can be exchanged, and an inductive argument lifts these exchanges to the global reordering theorem. Rather than replacing the reordering argument with a refinement proof, we formalize the local swap directly in ACL2.

The Chandy-Lamport algorithm has previously been mechanized outside ACL2. Most closely related is the Isabelle/HOL development of Fiedler and Traytel~\cite{FiedlerTraytel20}, which proves termination and end-to-end snapshot correctness and includes a reordering argument based on prerecording/postrecording classification and event swaps. \textit{Our contribution is therefore not the first mechanization of this argument.} The main difference is that their proof establishes existentially that a suitable reordered trace exists, whereas our ACL2 development verifies an explicit executable transformation: \texttt{swap-first-after-before} identifies a post/pre inversion and \texttt{reorder-inputs} repeatedly eliminates such inversions, with proofs of legality, state equivalence, termination, and preservation of the before/after partition. In addition, their development considers a single untagged snapshot, while our model supports SID-indexed, potentially overlapping checkpoints, requiring auxiliary cut metadata and invariants relating that metadata to the implementation state.

\section{Conclusion and Future Work}
\label{sec:concl}

We have presented an ACL2 formalization of the execution reordering theorem underlying the Chandy-Lamport distributed snapshot algorithm. The proof establishes that an execution containing interleaved prerecording and postrecording events can be transformed through repeated adjacent swaps, into a state-equivalent execution in which all prerecording events precede all postrecording events. The development formalizes both the local commutativity result for a single exchange and the inductive argument that lifts these exchanges to the complete reordering. 

The mechanization illustrates the gap that can exist between the apparent simplicity of a concurrency argument and the proof obligations required to certify it. The local swap is not justified merely because the two events belong to different processes, and the global reordering is not merely a list-sorting argument because event classification depends on the evolving execution state. 
Our experience further suggests that generative AI can make this exploratory proof development more accessible to beginning users by accelerating counterexample search, invariant refinement, and lemma discovery.

The present theorem is intended as a component of a broader verification of distributed checkpointing. Our operational model already contains process crash and recovery transitions for this reason, although these behaviors are outside the classical Chandy-Lamport reordering argument and not used in the theorem proved here. Our next objective is to use the verified snapshot result as part of a larger proof of a checkpointing protocol that includes failures, restoration from recorded local and channel state, and coordinated recovery. Such a proof will require relating the state captured by a completed snapshot to the state reconstructed after recovery and establishing the conditions under which execution can safely resume. Furthermore, we will investigate whether the local swap methodology used here can support mechanization of other distributed algorithms whose correctness arguments rely on transforming executions. Many informal concurrency proofs reason by commuting independent actions until an execution reaches a normal form. The Chandy-Lamport theorem provides a compact example in which the local transformation, its enabling conditions, and the global induction can be isolated explicitly. Developing reusable ACL2 abstractions for such event transformation arguments may make similar proofs easier to formulate and mechanize across a wider class of distributed and concurrent systems.

\subsection*{Acknowledgments}
We thank the  reviewers for insightful comments that significantly improved the final presentation.  For instance, the scenario presented in Section \ref{subsec:fifo} was conceived to address a challenge from a reviewer.


\begin{thebibliography}{10}
\providecommand{\bibitemdeclare}[2]{}
\providecommand{\surnamestart}{}
\providecommand{\surnameend}{}
\providecommand{\urlprefix}{Available at }
\providecommand{\url}[1]{\texttt{#1}}
\providecommand{\href}[2]{\texttt{#2}}
\providecommand{\urlalt}[2]{\href{#1}{#2}}
\providecommand{\doi}[1]{doi:\urlalt{https://doi.org/#1}{#1}}
\providecommand{\eprint}[1]{arXiv:\urlalt{https://arxiv.org/abs/#1}{#1}}
\providecommand{\bibinfo}[2]{#2}

\bibitemdeclare{misc}{ACL2LearningCurve}
\bibitem{ACL2LearningCurve}
\bibinfo{author}{\surnamestart {ACL2 Community}\surnameend}: \emph{\bibinfo{title}{How Long Does It Take to Become an Effective User?}}
\newblock \bibinfo{howpublished}{ACL2 Documentation}.
\newblock \urlprefix\url{https://acl2.org/doc/index-seo.php?path=5271/7534/875/1023/452/34859}.
\newblock \bibinfo{note}{Accessed September 2026}.

\bibitemdeclare{misc}{FlinkCheckpointing}
\bibitem{FlinkCheckpointing}
\bibinfo{author}{\surnamestart {Apache Software Foundation}\surnameend} (\bibinfo{year}{2026}): \emph{\bibinfo{title}{Apache Flink: Stateful Stream Processing}}.
\newblock \bibinfo{howpublished}{Apache Flink Documentation}.
\newblock \urlprefix\url{https://nightlies.apache.org/flink/flink-docs-master/docs/concepts/stateful-stream-processing/}.
\newblock \bibinfo{note}{Accessed October 2026}.

\bibitemdeclare{article}{BevierYoung92}
\bibitem{BevierYoung92}
\bibinfo{author}{William~R. \surnamestart Bevier\surnameend} \& \bibinfo{author}{William~D. \surnamestart Young\surnameend} (\bibinfo{year}{1992}): \emph{\bibinfo{title}{Machine Checked Proofs of the Design of a Fault-Tolerant Circuit}}.
\newblock {\slshape \bibinfo{journal}{Formal Aspects of Computing}} \bibinfo{volume}{4}(\bibinfo{number}{6A}), pp. \bibinfo{pages}{755--775}, \doi{10.1007/BF03180571}.

\bibitemdeclare{techreport}{BlumofePlaxtonRay99}
\bibitem{BlumofePlaxtonRay99}
\bibinfo{author}{Robert~D. \surnamestart Blumofe\surnameend}, \bibinfo{author}{C.~Greg \surnamestart Plaxton\surnameend} \& \bibinfo{author}{Sandip \surnamestart Ray\surnameend} (\bibinfo{year}{1999}): \emph{\bibinfo{title}{Verification of a Concurrent Deque Implementation}}.
\newblock \bibinfo{type}{Technical Report} \bibinfo{number}{TR-99-11}, \bibinfo{institution}{Department of Computer Sciences, The University of Texas at Austin}.

\bibitemdeclare{article}{ChandyLamport85}
\bibitem{ChandyLamport85}
\bibinfo{author}{K.~Mani \surnamestart Chandy\surnameend} \& \bibinfo{author}{Leslie \surnamestart Lamport\surnameend} (\bibinfo{year}{1985}): \emph{\bibinfo{title}{Distributed Snapshots: Determining Global States of Distributed Systems}}.
\newblock {\slshape \bibinfo{journal}{ACM Transactions on Computer Systems}} \bibinfo{volume}{3}(\bibinfo{number}{1}), pp. \bibinfo{pages}{63--75}, \doi{10.1145/214451.214456}.

\bibitemdeclare{article}{FiedlerTraytel20}
\bibitem{FiedlerTraytel20}
\bibinfo{author}{Ben \surnamestart Fiedler\surnameend} \& \bibinfo{author}{Dmitriy \surnamestart Traytel\surnameend} (\bibinfo{year}{2020}): \emph{\bibinfo{title}{A Formal Proof of the {Chandy--Lamport} Distributed Snapshot Algorithm}}.
\newblock {\slshape \bibinfo{journal}{Archive of Formal Proofs}}.
\newblock \urlprefix\url{https://isa-afp.org/entries/Chandy_Lamport.html}.
\newblock \bibinfo{note}{Formal proof development in Isabelle/HOL}.

\bibitemdeclare{phdthesis}{Goldschlag92}
\bibitem{Goldschlag92}
\bibinfo{author}{David~M. \surnamestart Goldschlag\surnameend} (\bibinfo{year}{1992}): \emph{\bibinfo{title}{Mechanically Verifying Concurrent Programs}}.
\newblock Ph.D. thesis, \bibinfo{school}{The University of Texas at Austin}.

\bibitemdeclare{misc}{ACL2LearningCurveOld}
\bibitem{ACL2LearningCurveOld}
\bibinfo{author}{Matt \surnamestart Kaufmann\surnameend} \& \bibinfo{author}{J.~Strother \surnamestart Moore\surnameend} (\bibinfo{year}{1998}): \emph{\bibinfo{title}{How Long Does It Take to Become an Effective User?}}
\newblock \bibinfo{howpublished}{ACL2 Version 2.3 Documentation}.
\newblock \urlprefix\url{https://www.cs.utexas.edu/users/moore/acl2/v2-3/acl2-doc-48.html}.
\newblock \bibinfo{note}{States that a suitably prepared user will probably take several months to become an effective ACL2 user}.

\bibitemdeclare{inproceedings}{KaufmannSumners02}
\bibitem{KaufmannSumners02}
\bibinfo{author}{Matt \surnamestart Kaufmann\surnameend} \& \bibinfo{author}{Rob \surnamestart Sumners\surnameend} (\bibinfo{year}{2002}): \emph{\bibinfo{title}{Efficient Rewriting of Operations on Finite Structures in {ACL2}}}.
\newblock In: {\slshape \bibinfo{booktitle}{Proceedings of the Third International Workshop on the ACL2 Theorem Prover and its Applications}}.

\bibitemdeclare{article}{Moore99}
\bibitem{Moore99}
\bibinfo{author}{J.~Strother \surnamestart Moore\surnameend} (\bibinfo{year}{1999}): \emph{\bibinfo{title}{A Mechanically Checked Proof of a Multiprocessor Result via a Uniprocessor View}}.
\newblock {\slshape \bibinfo{journal}{Formal Methods in System Design}} \bibinfo{volume}{14}(\bibinfo{number}{2}), pp. \bibinfo{pages}{213--228}, \doi{10.1023/A:1008624904634}.

\bibitemdeclare{article}{MoorePorter02}
\bibitem{MoorePorter02}
\bibinfo{author}{J.~Strother \surnamestart Moore\surnameend} \& \bibinfo{author}{George \surnamestart Porter\surnameend} (\bibinfo{year}{2002}): \emph{\bibinfo{title}{The Apprentice Challenge}}.
\newblock {\slshape \bibinfo{journal}{ACM Transactions on Programming Languages and Systems}} \bibinfo{volume}{24}(\bibinfo{number}{3}), pp. \bibinfo{pages}{193--216}, \doi{10.1145/514188.514189}.

\bibitemdeclare{misc}{MPIStandard}
\bibitem{MPIStandard}
\bibinfo{author}{\surnamestart {MPI Forum}\surnameend} (\bibinfo{year}{2023}): \emph{\bibinfo{title}{{MPI}: A Message-Passing Interface Standard, Version 4.1}}.
\newblock \bibinfo{howpublished}{\url{https://www.mpi-forum.org/docs/mpi-4.1/mpi41-report.pdf}}.
\newblock \bibinfo{note}{See Section 3.5, Semantics of Point-to-Point Communication}.

\bibitemdeclare{misc}{OpenAIChatGPT}
\bibitem{OpenAIChatGPT}
\bibinfo{author}{\surnamestart {OpenAI}\surnameend} (\bibinfo{year}{2026}): \emph{\bibinfo{title}{ChatGPT}}.
\newblock \bibinfo{howpublished}{\url{https://chatgpt.com/}}.
\newblock \bibinfo{note}{Accessed September 2026}.

\bibitemdeclare{article}{RaySumners13}
\bibitem{RaySumners13}
\bibinfo{author}{Sandip \surnamestart Ray\surnameend} \& \bibinfo{author}{Rob \surnamestart Sumners\surnameend} (\bibinfo{year}{2013}): \emph{\bibinfo{title}{Specification and Verification of Concurrent Programs Through Refinements}}.
\newblock {\slshape \bibinfo{journal}{Journal of Automated Reasoning}} \bibinfo{volume}{51}(\bibinfo{number}{3}), pp. \bibinfo{pages}{241--280}, \doi{10.1007/s10817-012-9258-1}.

\bibitemdeclare{article}{Russinoff92}
\bibitem{Russinoff92}
\bibinfo{author}{David~M. \surnamestart Russinoff\surnameend} (\bibinfo{year}{1992}): \emph{\bibinfo{title}{A Verification System for Concurrent Programs Based on the {Boyer--Moore} Prover}}.
\newblock {\slshape \bibinfo{journal}{Formal Aspects of Computing}} \bibinfo{volume}{4}(\bibinfo{number}{1S}), pp. \bibinfo{pages}{597--611}, \doi{10.1007/BF03180564}.

\bibitemdeclare{article}{Russinoff94}
\bibitem{Russinoff94}
\bibinfo{author}{David~M. \surnamestart Russinoff\surnameend} (\bibinfo{year}{1994}): \emph{\bibinfo{title}{A Mechanically Verified Incremental Garbage Collector}}.
\newblock {\slshape \bibinfo{journal}{Formal Aspects of Computing}} \bibinfo{volume}{6}(\bibinfo{number}{4}), pp. \bibinfo{pages}{359--390}, \doi{10.1007/BF01211305}.

\bibitemdeclare{inproceedings}{Sumners00}
\bibitem{Sumners00}
\bibinfo{author}{Rob \surnamestart Sumners\surnameend} (\bibinfo{year}{2000}): \emph{\bibinfo{title}{An Incremental Stuttering Refinement Proof of a Concurrent Program in {ACL2}}}.
\newblock In \bibinfo{editor}{Matt \surnamestart Kaufmann\surnameend} \& \bibinfo{editor}{J.~Strother \surnamestart Moore\surnameend}, editors: {\slshape \bibinfo{booktitle}{Proceedings of the 2nd International Workshop on the ACL2 Theorem Prover and Its Applications}}, \bibinfo{address}{Austin, Texas}.

\bibitemdeclare{inproceedings}{Sumners17}
\bibitem{Sumners17}
\bibinfo{author}{Rob \surnamestart Sumners\surnameend} (\bibinfo{year}{2017}): \emph{\bibinfo{title}{Proof Reduction of Fair Stuttering Refinement of Asynchronous Systems and Applications}}.
\newblock In \bibinfo{editor}{Jr. \surnamestart Warren A.~Hunt\surnameend} \& \bibinfo{editor}{Anna \surnamestart Slobodova\surnameend}, editors: {\slshape \bibinfo{booktitle}{Proceedings of the Fourteenth International Workshop on the ACL2 Theorem Prover and its Applications}}, {\slshape \bibinfo{series}{Electronic Proceedings in Theoretical Computer Science}} \bibinfo{volume}{249}, pp. \bibinfo{pages}{78--94}, \doi{10.4204/EPTCS.249.6}.

\end{thebibliography}
\end{document}